\pdfoutput=1

\documentclass[mathematics,article,accept,pdftex,moreauthors]{Definitions/mdpi}
\usepackage{algorithmic}
\usepackage{algorithm}
\firstpage{1}
\pubvolume{14}
\issuenum{9}
\articlenumber{1512}
\pubyear{2026}
\copyrightyear{2026}
\doinum{10.3390/math14091512}
\externaleditor{Chengjie Sun}
\datereceived{11 March 2026}
\daterevised{12 April 2026}
\dateaccepted{27 April 2026}
\datepublished{30 April 2026}

\Title{Repulsive Guidance for Memorization Mitigation\texorpdfstring{\\}{ }in Text-to-Music Diffusion Models}

\Author{Taehyeon Kim $^{1}$\orcidC{}, Hangyeol Lee $^{1}$, Chang Wook Ahn $^{1,}$*\orcidB{} and Man-Je Kim $^{2,}$*\orcidA{}}
\AuthorNames{Taehyeon Kim, Hangyeol Lee, Chang Wook Ahn and Man-Je Kim}
\address{%
$^{1}$ \quad AI Graduate School, Gwangju Institute of Science and Technology, Gwangju 61005, Republic of Korea; esteban12@gm.gist.ac.kr (T.K.); leegyeol@gm.gist.ac.kr (H.L.) \\
$^{2}$ \quad Convergence of AI, Chonnam National University, Gwangju 61186, Republic of Korea}

\corres{Correspondence: cwan@gist.ac.kr (C.W.A.); jaykim0104@jnu.ac.kr (M.-J.K.)}

\abstract{Recent progress in text-to-music generation has enabled high-quality audio synthesis from natural language prompts. However, such models are at risk of unintended replication, raising concerns regarding originality and intellectual property. While training-time mitigation strategies can address this issue, they typically require retraining or curated datasets, limiting their practicality for large-scale systems. Inference-time methods provide a lightweight alternative but often involve a trade-off between fidelity and memorization risk. This work introduces repulsive guidance (RG), a systematic inference-time mitigation strategy that reduces memorization without disrupting the intended conditional guidance from the text prompt. RG operates by enforcing divergence between dual diffusion trajectories through a repulsive term applied only during early denoising steps, without reversing the conditional guidance from the prompt. Experiments on MusicBench with the Tango model demonstrate that RG offers a complementary mitigation strategy, providing new insights into balancing fidelity and memorization risk.}

\begin{document}

\section{Introduction}
\label{sec:1}

Text-to-music generation has recently achieved significant progress, producing high-quality and stylistically coherent audio from natural-language descriptions. Models such as MusicGen~\cite{MusicGen}, MusicLM~\cite{MusicLM}, Moûsai~\cite{Mousai}, and Mustango~\cite{Mustango} demonstrate that large-scale generative architectures can capture both semantic and musical structure, enabling controllable and expressive synthesis. As these models are increasingly deployed in creative applications, however, concerns regarding originality and intellectual property have become more prominent. When trained on large collections of copyrighted audio, diffusion-based generators may unintentionally reproduce training examples, leading to potential legal and ethical risks.

Despite this progress, concerns remain about originality and intellectual property, as models trained on copyrighted data risk unintended replication. Studies on audio latent diffusion models~\cite{Memorization2,Memorization3,Memorization4} show that replication arises more frequently when dataset size is limited or duplicated, and that sampling dynamics strongly influence whether a model converges toward memorized outputs. Evaluations of large-scale music generation systems such as MusicLM~\cite{MusicLM} and MusicLDM~\cite{MusicLDM} similarly report that a nontrivial portion of generated audio exhibits near-duplicate similarity to training data. These findings motivate the development of techniques that can mitigate memorization while preserving the fidelity and semantic alignment of the generated content.

Existing approaches to this problem can be broadly divided into training-time and inference-time strategies. Training-time mitigation strategies, such as dataset curation or mixup-based augmentation~\cite{MusicLDM}, can reduce the likelihood of replication but require retraining or modifying large-scale datasets, limiting their practicality in many real-world scenarios. Unlike training-time strategies, inference-time mitigation strategies in latent diffusion models do not require retraining and can be grouped into trajectory-level and prompt-level interventions. Trajectory-level interventions~\cite{AMG,OG} explicitly steer denoising paths away from memorization-prone regions. Meanwhile, prompt-level interventions~\cite{Prompt,Prompt2} mitigate overfitting by perturbing trigger tokens, thereby weakening reliance on specific prompts and indirectly reshaping the attraction basin that drives memorization. Despite their flexibility, existing methods exhibit distinct limitations, as some require costly access to training data during sampling, while others reverse the original guidance, potentially degrading fidelity or disrupting prompt alignment.

In this work, we investigate how inference-time memorization mitigation strategies can be adapted to text-to-music diffusion models while preserving fidelity. To this end, we propose \textit{repulsive guidance (RG)}, an inference-time mitigation method that introduces an additional guidance component to counteract memorization without disrupting the conditional guidance from the text prompt. The main contributions of this work are summarized as follows:
\begin{itemize}[topsep=5pt]
\item Repulsive Guidance Formulation: We introduce RG, an inference-time strategy that encourages controlled divergence between diffusion trajectories without requiring retraining.
\item Adaptation to Music Generation: We analyze memorization in the music domain and highlight challenges that are not adequately addressed by inference-time mitigation methods developed for image generation.
\item Fidelity--Safety Trade-off Analysis: Through experiments across dataset scales and parameter settings, we provide an empirical analysis of how RG balances fidelity and memorization risk in text-to-music generation.
\end{itemize}

The remainder of this paper is organized as follows. Section~\ref{sec:2} reviews related work and provides background on memorization in diffusion models. Section~\ref{sec:3} presents the proposed repulsive guidance method. Section~\ref{sec:4} describes the experimental setup and evaluation method. Section~\ref{sec:5} reports and analyzes the experimental results. Section~\ref{sec:6} discusses the computational trade-offs and the broader applicability of the proposed method. Finally, Section~\ref{sec:7} concludes the paper.

\section{Related Work}
\label{sec:2}

\subsection{Latent Diffusion Models and Classifier-Free Guidance}

Let $\mathbf{x}\in \mathbb{R}^{N}$ denote a discrete audio waveform of length $N$ samples. A latent diffusion model~\cite{LDM} first compresses the audio into a low-dimensional autoencoder latent $\mathcal{E}(\mathbf{x})=\mathbf{z}$ through an encoder $\mathcal{E}$, and reconstructs it using a decoder $\mathcal{D}$ as $\mathcal{D}(\mathbf{z})=\mathbf{x}$. The diffusion process is then applied in the latent space $\mathbf{z}$. Let $z_{0}=\mathbf{z}$ denote the initial diffusion latent. During the forward diffusion process, Gaussian noise is gradually added over $T$ timesteps so that the final latent $z_{T}$ approaches an isotropic Gaussian distribution $\mathcal{N}(0,I)$. At an arbitrary timestep $t$, the marginal distribution is given by
\begin{align}
q(z_t \mid z_0)
= \mathcal{N}\!\bigl(\sqrt{\bar\alpha_t}\,z_0,\ (1 - \bar\alpha_t)\mathbf{I}\bigr),
\label{eq:forward}
\end{align}
where $\alpha _{t}=1-\beta _{t}$, $\bar{\alpha}_{t}=\prod _{s=1}^{t}\alpha _{s}$ and $\beta _{t}\in (0,1)$, $t=1,\dots ,T$, is the noise schedule controlling the amount of noise injected at each step. The reverse process is parameterized by a neural network $\epsilon _{\theta}$ that predicts the noise $\boldsymbol{\epsilon}_{t}$ from the noisy latent $z_{t}$ and the timestep $t$. The model is trained by minimizing
\begin{align}
\mathcal{L}(\theta)
= \mathbb{E}_{\boldsymbol{\varepsilon}\sim\mathcal{N}(0,I),\,t}
\bigl[\bigl\|\boldsymbol{\varepsilon}_t - \varepsilon_\theta(z_t, t)\bigr\|_2^2\bigr],
\label{eq:loss}
\end{align}
where conditioning on a text prompt is incorporated by providing the prompt embedding as an additional input to $\varepsilon _{\theta}(\cdot )$.

This latent diffusion formulation has emerged as a central framework for text-to-music and text-to-audio generation. Operating in a compressed latent space substantially reduces computational cost while maintaining perceptual fidelity, which is particularly important for music signals that span tens of seconds at high sample rates. Originally introduced for image synthesis, this approach has since been adapted to music and audio domains in systems such as AudioLDM~\cite{AudioLDM}, AudioLDM2~\cite{AUdioLDM2}, MusicLDM~\cite{MusicLDM}, Tango~\cite{Tango}, Tango2~\cite{Tango2}, and Mustango~\cite{Mustango}, demonstrating that latent-space diffusion scales effectively to large datasets and complex musical structures. AudioLDM~\cite{AudioLDM} introduced a continuous latent diffusion framework for text-to-audio generation, leveraging CLAP-based~\cite{CLAP} audio--text embeddings to guide generation without requiring paired supervision during diffusion training, while enabling zero-shot audio manipulations such as style transfer and inpainting. Building on this approach, AudioLDM2~\cite{AUdioLDM2} proposed a unified framework for general audio generation by introducing the language of audio (LOA), a self-supervised semantic representation derived from AudioMAE features, combined with autoregressive modeling and latent diffusion. MusicLDM~\cite{MusicLDM} further adapted latent diffusion models to the music domain, focusing on capturing long-term temporal structure and musical coherence. Tango~\cite{Tango} explored an alternative conditioning strategy by replacing CLAP with a frozen instruction-tuned FLAN-T5~\cite{FLAN_T5} encoder and introduced pressure-aware audio mixing for data augmentation, improving robustness under limited data. Tango2~\cite{Tango2} extended this line by incorporating preference-based alignment through diffusion-based direct preference optimization on a synthesized dataset, improving semantic fidelity and temporal consistency. Mustango~\cite{Mustango} further enhanced controllability by incorporating instruction tuning and improved text conditioning mechanisms. Furthermore, more recently,~ref.~\cite{kim2025enhancing} investigated parameter-efficient adaptation of diffusion-based music generation models by incorporating low-rank adaptation (LoRA) into AudioLDM.

A key component enabling precise semantic control in these models is CFG~\cite{CFG}. CFG jointly trains conditional and unconditional objectives by randomly dropping conditioning during training, and at inference time it injects conditional information into the denoising trajectory by interpolating between unconditional and conditional noise predictions:
\begin{align}
\hat\varepsilon_t
= \varepsilon_u
+ w \cdot (\varepsilon_c - \varepsilon_u),
\label{eq:cfg}
\end{align}
where $\varepsilon _{u}$ and $\varepsilon _{c}$ denote the unconditional and conditional noise estimates, respectively, and $w$ is the guidance scale. While increasing $w$ improves prompt adherence, it concentrates denoising trajectories and reduces diversity. In particular, the term $\Delta \varepsilon _{t}=\varepsilon _{c}-\varepsilon _{u}$ can be interpreted as a directional force that steers the trajectory toward prompt-consistent modes. When its magnitude becomes large, the sampling process is dominated by the text condition, leading to convergence toward specific modes of the training distribution and resulting in memorization.

\subsection{Memorization in Text-to-Audio Diffusion Models}

Memorization in diffusion-based generators is increasingly recognized as a systematic behavior shaped by finite training data and sampling dynamics, rather than a rare anomaly~\cite{AMG,OG}. In text-to-music generation, for example, MusicLDM~\cite{MusicLDM} reported replication-related concerns and proposed beat-synchronous mixup strategies to improve novelty, suggesting that diffusion-based music generators can converge toward memorization-prone regions of the training distribution.

\begin{figure}[H]
  \includegraphics[width=0.98\linewidth]{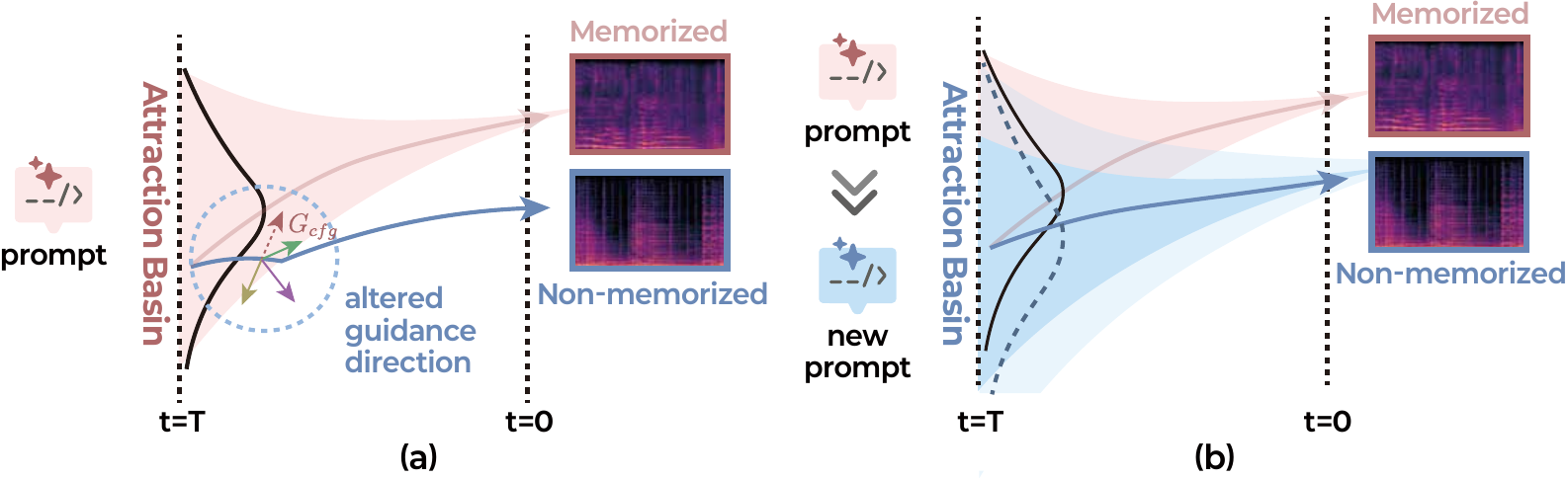}
  \caption{Two paradigms of inference-time memorization mitigation. (\textbf{a}) \textbf{Trajectory-level}~\cite{AMG,OG}: alters the guidance direction to steer the denoising trajectory away from memorization. (\textbf{b}) \textbf{Prompt-level}~\cite{Prompt,Prompt2}: alters the input prompt to perturb and reduce memorization.}
  \label{fig:1}
\end{figure}

Existing mitigation strategies can be broadly categorized into training-time and inference-time approaches. Training-time methods, such as mixup-based augmentation~\cite{MusicLDM}, reduce replication during model learning but require retraining or dataset modification. In contrast, inference-time approaches operate without retraining and can be divided into trajectory-level and prompt-level interventions. Trajectory-level methods~\cite{AMG,OG} (Figure~\ref{fig:1}a) explicitly modify denoising trajectories to avoid memorization-prone regions. AMG~\cite{AMG} adjusts CFG~\cite{CFG} schedules based on similarity to nearest training samples, but incurs significant computational overhead due to per-step neighbor search. This approach has been further extended to text-to-audio generation~\cite{AudioAMG}. Ref.~\cite{OG} instead mitigates memorization by applying Opposing Guidance (OG) without explicit nearest-neighbor comparisons. Prompt-level interventions~\cite{Prompt,Prompt2} (Figure~\ref{fig:1}b) address memorization by perturbing trigger tokens, thereby reducing over-reliance on specific prompts and indirectly influencing trajectory dynamics. Ref.~\cite{Prompt} mitigates replication by randomly perturbing the input prompt, thereby weakening the prompt--data correspondence that drives memorization. Ref.~\cite{Prompt2} identifies and modifies tokens that strongly contribute to memorization, enabling targeted suppression of memorization-inducing prompts.

Complementary to mitigation, recent work has developed evaluation and attribution tools within audio-generation pipelines.~Ref.~\cite{Memorization2} analyzed memorization in audio latent diffusion models~\cite{Tango} trained on AudioCaps~\cite{AudioCaps}, showing that observed replication varies with dataset scale and the choice of similarity metrics. Ref.~\cite{Memorization3} proposed a model-agnostic evaluation protocol based on multiple music similarity measures, and ref.~\cite{Memorization4} introduced an embedding-based attribution approach that links generated outputs to specific training audio samples. Collectively, these studies position memorization as a fundamental challenge for safe and trustworthy audio generative modeling. Recent work has further examined the reliability of evaluation metrics for generative audio and music. Ref.~\cite{FADAdapt} showed that FAD-based evaluation~\cite{FAD} is sensitive to sample size, reference-set choice, and embedding selection, while ref.~\cite{KAD} proposed Kernel Audio Distance (KAD), a distribution-free and computationally efficient alternative with stronger alignment to human judgments.

Although primarily developed in the broader audio-generation context, these findings naturally extend to text-to-music systems, where long-range harmonic and rhythmic coherence can make memorization more perceptually pronounced. However, existing approaches either rely on explicit comparison with training data or modify the guidance mechanism, introducing computational overhead or potential fidelity degradation. In contrast, our approach mitigates memorization by encouraging controlled divergence between diffusion trajectories, without reversing the original guidance direction or requiring access to training data.

\section{Proposed Method}
\label{sec:3}

\begin{figure}[H]
  \includegraphics[width=0.99\linewidth]{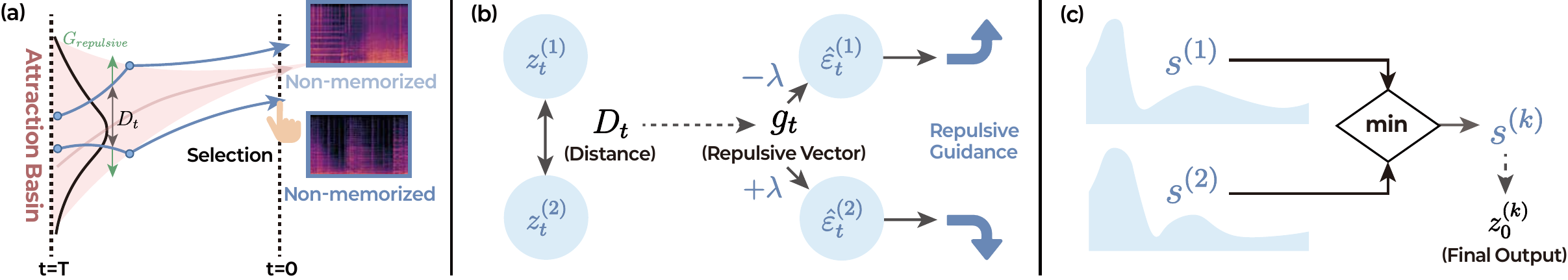}
  \caption{Overview of the proposed repulsive guidance (RG). (\textbf{a}) Dual-trajectory sampling begins from two independently drawn noise latents. (\textbf{b}) At each timestep, the repulsive direction is computed from the distance between trajectories and modulated by a time-dependent repulsion scale. (\textbf{c}) The cumulative CFG magnitude is tracked for both trajectories, and the final output is selected as the sample with the lower accumulated risk.}
  \label{fig:2}
\end{figure}

As outlined in Algorithm~\ref{alg:rg}, we propose RG, an inference-time strategy that mitigates memorization by enforcing divergence between two diffusion trajectories. Starting from independent Gaussian noise, two latent samples $z_{t}^{(1)}$ and $z_{t}^{(2)}$ evolve in parallel. At each timestep $t$, we compute their CFG directions $\Delta \varepsilon _{t}^{(k)}$ and accumulate their $\ell _{2}$ norms $s^{(k)}$ as a proxy for memorization risk, motivated by prior observations that memorized samples exhibit consistently larger CFG magnitudes. During early denoising steps ($t>\tau _{k}$), where $\tau _{k}$ denotes a trajectory-specific transition point, the latent distance $D_{t}$ is used to normalize a repulsive vector $g_{t}$, which is then applied with opposite signs to $\varepsilon _{t}^{(1)}$ and $\varepsilon _{t}^{(2)}$. The resulting adjusted directions are used in the DDPM~\cite{DDPM} update, explicitly counteracting trajectory collapse and encouraging controlled divergence. After sampling completes, the trajectory with the lower accumulated risk is selected as the final output $z_{0}^{(k)}$ (as shown in Figure~\ref{fig:2}).

\begin{algorithm}[H]
    \caption{RG for text-to-music diffusion models}
    \label{alg:rg}
    \textbf{Input}: Prompt $\mathbf{c}$, diffusion steps $T$, guidance scale $w$, repulsion strength $\lambda$ \\
    \textbf{Output}: Generated latent $z^{(k^\ast)}_0$
    \begin{algorithmic}[1]
        \STATE Initialize dual trajectories $z_T^{(1)}, z_T^{(2)} \sim \mathcal{N}(0,I)$
        \STATE Initialize risk scores $s^{(1)} \gets 0$, $s^{(2)} \gets 0$
        \STATE Set transition rule for $\tau_1,\tau_2$

        \FOR{$t = T$ \textbf{down to} $1$}
            \STATE Compute CFG terms $\Delta\varepsilon_t^{(1)}, \Delta\varepsilon_t^{(2)}$
            \STATE Compute normalized repulsive vector $g_t$ (Equation~(\ref{eq:repulsive_vector}))
            \FOR{$k = 1$ \textbf{to} $2$}
                \STATE Compute repulsion scale $\beta_k$ (Equation~(\ref{eq:repulsion_scale}))
                \STATE Compute guided noise $\hat{\varepsilon}_t^{(k)}$ (Equation~(\ref{eq:guided_noise}))
                \STATE Accumulate risk scores $s^{(k)} \gets s^{(k)} + \|\Delta\varepsilon_t^{(k)}\|_2$
                \STATE Update trajectory $z_{t-1}^{(k)}$ via DDPM
            \ENDFOR
        \ENDFOR

        \STATE Select output $k^\ast = \arg\min_k s^{(k)}$
        \STATE \textbf{return} Generated latent $z^{(k^\ast)}_0$
    \end{algorithmic}
\end{algorithm}

\subsection{Repulsive Direction Calculation}

To prevent the two latent trajectories from collapsing into the same attraction basin, we introduce an explicit repulsive interaction during the denoising process. At each timestep $t$, we first measure the distance between the two latent states:
\begin{align}
D_t = \lVert z_t^{(2)} - z_t^{(1)} \rVert_2.
\label{eq:distance}
\end{align}

This distance is then used to define a repulsive direction that encourages separation between the trajectories. Specifically, we compute a normalized repulsion vector pointing from $z_{t}^{(1)}$ to $z_{t}^{(2)}$, normalized by the distance with a small constant $\varepsilon$ for numerical stability:
\begin{align}
g_t = \frac{z_t^{(2)} - z_t^{(1)}}{D_t + \varepsilon}.
\label{eq:repulsive_vector}
\end{align}

The normalized vector $g_{t}$ is applied with opposite signs to the two trajectories in subsequent updates, explicitly pushing them apart in latent space. This design ensures that even when the initial noise samples are close, the corresponding denoising paths are actively encouraged to diverge, reducing the likelihood of trajectory collapse.

\subsection{Repulsive Scale Calculation}

The normalized repulsive vector $g_{t}$ is weighted by a scaling factor $\beta _{k}$, which determines both the magnitude and the direction of the repulsion applied to each trajectory $z_{t}^{(k)}$. The value of $\beta _{k}$ depends on the trajectory index $k\in \{1,2\}$ and whether the denoising step has passed its transition point. Formally,
\begin{align}
\beta_k =
\begin{cases}
(-1)^{k}\lambda, & \text{if } t > \tau_k, \\
0, & \text{otherwise},
\end{cases}
\label{eq:repulsion_scale}
\end{align}
where $\lambda$ controls the strength of the repulsive force. The transition point $\tau _{k}$ denotes the timestep at which repulsion is disabled and is set to the first local minimum of the CFG norm, following~\cite{OG}. In practice, it is detected online during sampling, although a static schedule may be used as a simplified alternative. This design restricts repulsion to early denoising steps, when trajectory collapse is most likely to occur.

\subsection{Trajectory Update with Repulsive Guidance Term}

At each timestep $t$, the final denoising direction for each trajectory $z_{t}^{(k)}$ is obtained by combining three components: the unconditional noise prediction $\varepsilon _{u}^{(k)}$, the CFG term $w\,\Delta \varepsilon _{t}^{(k)}$, and the repulsive adjustment $\beta _{k}g_{t}$. The combined update is given by
\begin{align}
\hat\varepsilon_t^{(k)}
= \varepsilon_u^{(k)}
+ w\,\Delta\varepsilon_t^{(k)}
+ \beta_k g_t.
\label{eq:guided_noise}
\end{align}

In this formulation, the CFG component $\Delta \varepsilon _{t}^{(k)}=\varepsilon _{c}^{(k)}-\varepsilon _{u}^{(k)}$ maintains alignment with the input prompt, while the repulsive term $\beta _{k}g_{t}$ encourages the two trajectories to diverge in latent space. By applying repulsion only when needed and without altering the intended conditional direction, this update prevents the trajectories from collapsing into memorized regions during denoising.

\subsection{Sample Selection by Risk Minimization}

Prior work has shown that memorized outputs tend to exhibit larger CFG magnitudes throughout sampling~\cite{OG,Prompt2}. Following this observation, we measure the memorization risk of each trajectory by accumulating the $\ell _{2}$ norm of its CFG term over all timesteps. For trajectory $k\in \{1,2\}$, the risk score is defined as
\begin{equation}
s^{(k)} = \sum_{t=1}^{T} \lVert \Delta\varepsilon_t^{(k)} \rVert_2.
\label{eq:risk}
\end{equation}

A lower value of $s^{(k)}$ indicates weaker attraction toward training examples, and therefore, a safer trajectory. Once denoising is complete, the final output $z_{0}^{(k)}$ is chosen as the sample associated with the lower accumulated risk.

\begin{figure}[H]
  \includegraphics[width=0.95\linewidth]{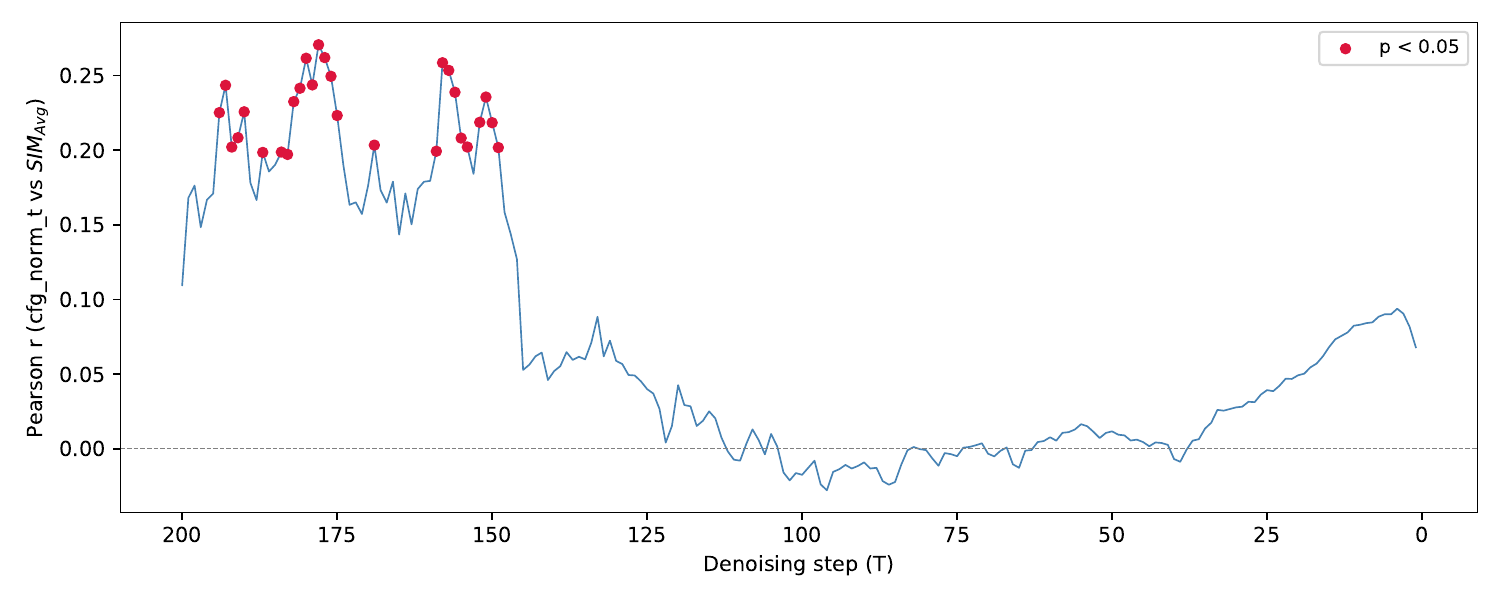}
  \caption{Per-step Pearson correlation between CFG magnitude $\Vert \Delta \varepsilon _{t}\Vert _{2}$ and similarity $SIM_{Avg}$ to training data. A positive correlation is observed in early denoising steps, indicating that larger CFG norms are associated with higher memorization risk.}
  \label{fig:3}
\end{figure}

To validate this assumption, we generate $N=100$ audio samples and record the per-step CFG norm $\Vert \Delta \varepsilon _{t}\Vert _{2}$ at each of the $T=200$ denoising steps, alongside the nearest-neighbor $SIM_{Avg}$ to 1000 training samples. We then compute the Pearson correlation between $\Vert \Delta \varepsilon _{t}\Vert _{2}$ and $SIM_{Avg}$ at each step independently. As shown in Figure~\ref{fig:3}, we observe a consistently positive and statistically significant ($p<0.05$) correlation during early denoising steps. This finding is consistent with prior work~\cite{OG,Prompt2} reporting that larger CFG magnitudes are associated with increased memorization, and extends this observation to the temporal structure of the denoising process. Therefore, we use the CFG norm as a trajectory-level risk indicator and aggregate it across all steps as in Equation~(\ref{eq:risk}), serving as a practical heuristic for selecting lower-risk trajectories.

\vspace{-6pt}

\section{Experiments}
\label{sec:4}

\subsection{Experimental Designs}

\looseness=-1 We evaluate the proposed RG under controlled settings using the MusicBench dataset~\cite{Mustango} with the Tango~\cite{Tango} backbone, which is known to exhibit memorization behavior~\cite{Memorization2}. MusicBench extends MusicCaps~\cite{MusicLM} by adding musically relevant control signals, enriched captions, and systematic audio--text augmentations, resulting in about 53K text--audio pairs. To assess scalability, we use both a 1K subset and the full dataset, which enables a systematic comparison of data size effects on memorization and model robustness.

As baselines, we include (1) No Mitigation, representing the unmitigated Tango model, (2) prompt-level intervention methods~\cite{Prompt}, including random token replacement and addition (RT), caption word repetition (WR), and random number addition (RNA), which were originally proposed to reduce overfitting to trigger tokens, and (3) Opposite Guidance (OG)~\cite{OG}, a trajectory-level intervention that reverses the CFG direction to avoid the attraction basin. Anti-Memorization Guidance~\cite{AMG} is not included, as its per-step nearest-neighbor checks against the training set both require direct access to training data at inference and incur substantial computational costs on large-scale datasets like MusicBench. Instead, we adopt OG as a representative trajectory-level baseline.

We train the Tango~\cite{Tango} backbone for 40 epochs on four NVIDIA A100 GPUs using AdamW~\cite{AdamW} optimizer with a learning rate of $4.5 \times 10^{-5}$ and a batch size of 24. All mitigation methods are applied only at inference time during sampling. Inference is performed with 200 denoising steps on a single A100 GPU, and each configuration is repeated 10 times with different random seeds. The trajectory update follows~\cite{Tango} with $w=3.0$, while $\lambda =1.0$ is empirically validated as a balance point across experiments.

\subsection{Evaluation Metrics}

To assess the fidelity and safety of generated music, we employ the following evaluation metrics:

Fidelity Metrics: To assess the fidelity of the generated music, following prior work~\cite{Mustango,MusicLDM}, we adopt the Fréchet Distance (FD) metric computed with two different audio embeddings. Specifically, $\mathit{FD}_{pann}$ is calculated using embeddings from a PANNs~\cite{PANNs} classifier, while $\mathit{FD}_{vgg}$ employs embeddings from VGGish~\cite{VGGish}. Using both provides complementary views of fidelity, and lower FD values indicate that the generated audio is closer to real data in the perceptual embedding space.

Safety (Similarity) Metrics: We compute similarity using CLAP~\cite{CLAP} audio embeddings, following the previous studies~\cite{Memorization2,MusicLDM}. Given embeddings of a generated sample $E^{g}$ and a training sample $E^{t}$, similarity is defined as cosine similarity $\mathit{SIM}(E^g,E^t) = \frac{{E^g}^\top \cdot E^t}{\lVert E^g \rVert \lVert E^t \rVert}$. We report $\mathit{SIM}_{Avg}$, the mean similarity across all training samples, and $\mathit{SIM}_{90}$, the proportion of generated samples with similarity above 0.9. While $\mathit{SIM}_{90}$ highlights highly memorized cases, $\mathit{SIM}_{Avg}$ captures broader distributional overlap with training data, offering a complementary view of memorization risk. Lower values indicate reduced risk of replication.

\section{Results}
\label{sec:5}

\subsection{Main Results}

Table~\ref{table:1} reports results on MusicBench with both the 1K subset and the full training~set. All results are reported as mean $\pm$ standard deviation over 10 independent runs with different random seeds, providing a measure of generation stability across stochastic initializations.

The \textit{No Mitigation} baseline exhibits consistently high similarity and the highest $\mathit{SIM}_{90}$ in both regimes, confirming that Tango can produce near-duplicate outputs under memorization-prone settings. Among the prompt-level interventions, WR and RNA slightly reduce similarity but degrade fidelity ($\mathit{FD}_{pann}$, $\mathit{FD}_{vgg}$) on the full training set. RT is more effective in lowering $\mathit{SIM}_{90}$, but this comes at the cost of substantial fidelity loss, revealing the inherent fidelity--safety trade-off. OG reduces $\mathit{SIM}_{90}$ but increases $\mathit{SIM}_{Avg}$, suggesting that guidance reversal can suppress extreme near-duplicate cases while pushing samples toward a more training-like manifold in terms of average proximity. Moreover, OG degrades fidelity, particularly on the full training set. This indicates that reversing CFG from the prompt may incur fidelity degradation.

In contrast, RG exhibits a different trade-off behavior. Across both dataset scales, RG reduces similarity while preserving fidelity close to the baseline. The only observable degradation appears in $\mathit{FD}_{pann}$ under the 1K setting, with no consistent fidelity decline in other configurations, suggesting that the impact on fidelity is minimal and condition-specific. Notably, RG consistently lowers $\mathit{SIM}_{Avg}$ across all settings and achieves a slight reduction in $\mathit{SIM}_{90}$. Given that $\mathit{SIM}_{90}$ captures highly memorized, near-duplicate cases, whereas $\mathit{SIM}_{Avg}$ reflects broader distributional overlap with the training data, these results indicate that RG effectively mitigates diffuse replication tendencies rather than solely suppressing extreme memorization instances.

\begin{table}[H]
\centering
\caption{Evaluation of generation fidelity and similarity for RG compared with baselines on MusicBench (1K and Full). All results are reported as mean $\pm$ standard deviation over 10 random seeds. Bold values indicate the best performance, and underlined values indicate the second best.}
\label{table:1}
\begin{adjustwidth}{-\extralength}{0cm}
\small
\begin{tabular*}{\linewidth}{@{\extracolsep{\fill}}lcccccccc}
\toprule
 & \multicolumn{4}{c}{\textbf{1K Size MusicBench Dataset}} & \multicolumn{4}{c}{\textbf{Full Size MusicBench Dataset}} \\
\midrule
\textbf{Model} & $\boldsymbol{FD}_{\boldsymbol{pann}}$ & $\boldsymbol{FD}_{\boldsymbol{vgg}}$ & $\boldsymbol{SIM}_{\mathbf{Avg}}$ & $\boldsymbol{SIM}_{\mathbf{90}}$ & $\boldsymbol{FD}_{\boldsymbol{pann}}$ & $\boldsymbol{FD}_{\boldsymbol{vgg}}$ & $\boldsymbol{SIM}_{\mathbf{Avg}}$ & $\boldsymbol{SIM}_{\mathbf{90}}$ \\
\midrule
No Mitigation & 41.41 & 4.41 & 0.5345 & 0.1592 & 28.44 & 2.65 & 0.4589 & 0.0432 \\
 & $\pm$ 0.41 & $\pm$ 0.37 & $\pm$ 0.0025 & $\pm$ 0.0155 & $\pm$ 0.37 & $\pm$ 0.20 & $\pm$ 0.0010 & $\pm$ 0.0038 \\
\midrule
RT & 51.25 & 6.19 & 0.5372 & \textbf{0.0238} & 39.84 & 5.01 & 0.4734 & \textbf{0.0151} \\
 & $\pm$ 0.60 & $\pm$ 0.30 & $\pm$ 0.0021 & $\pm$ 0.0049 & $\pm$ 0.72 & $\pm$ 0.22 & $\pm$ 0.0026 & $\pm$ 0.0020 \\
WR & 41.35 & 4.40 & 0.5348 & 0.1589 & 28.85 & 2.75 & \underline{0.4578} & 0.0414 \\
 & $\pm$ 0.42 & $\pm$ 0.41 & $\pm$ 0.0026 & $\pm$ 0.0161 & $\pm$ 0.28 & $\pm$ 0.20 & $\pm$ 0.0026 & $\pm$ 0.0056 \\
RNA & \textbf{41.18} & 4.42 & 0.5341 & 0.1545 & 28.68 & 2.77 & 0.4588 & 0.0426 \\
 & $\pm$ 0.57 & $\pm$ 0.34 & $\pm$ 0.0032 & $\pm$ 0.0167 & $\pm$ 0.21 & $\pm$ 0.24 & $\pm$ 0.0024 & $\pm$ 0.0035 \\
\midrule
OG & \underline{41.19} & 4.43 & 0.5355 & \underline{0.1479} & 28.68 & 2.81 & 0.4604 & \underline{0.0395} \\
 & $\pm$ 0.43 & $\pm$ 0.41 & $\pm$ 0.0041 & $\pm$ 0.0188 & $\pm$ 0.32 & $\pm$ 0.20 & $\pm$ 0.0019 & $\pm$ 0.0055 \\
\textbf{RG ($\boldsymbol{\lambda}=\mathbf{0.0}$)} & 41.87 & \textbf{4.22} & \underline{0.5283} & 0.1584 & \underline{28.14} & \underline{2.63} & \underline{0.4578} & 0.0415 \\
 & $\pm$ 0.47 & $\pm$ 0.16 & $\pm$ 0.0036 & $\pm$ 0.0146 & $\pm$ 0.27 & $\pm$ 0.20 & $\pm$ 0.0023 & $\pm$ 0.0035 \\
\textbf{RG ($\boldsymbol{\lambda}=\mathbf{1.0}$)} & 41.81 & \underline{4.32} & \textbf{0.5279} & 0.1521 & \textbf{28.05} & \textbf{2.59} & \textbf{0.4564} & 0.0421 \\
 & $\pm$ 0.62 & $\pm$ 0.31 & $\pm$ 0.0032 & $\pm$ 0.0094 & $\pm$ 0.36 & $\pm$ 0.12 & $\pm$ 0.0019 & $\pm$ 0.0037 \\
\bottomrule
\end{tabular*}
\end{adjustwidth}
\end{table}

\subsection{Listening Study: Perceptual Validation and Metric Alignment}

To evaluate whether the quantitative metrics capture perceptually meaningful differences, we conducted a pairwise A/B listening study. Twelve audio pairs were presented to eleven participants, who selected the output that was more similar to the reference and the one with higher perceived quality. The resulting majority preferences were then compared with the rankings produced by each metric. As shown in Table~\ref{table:2}, agreement rates vary systematically with the margin between compared pairs across all three metrics. For $\Delta SIM$, the Large-margin bucket achieves 100\% agreement with human judgments, indicating that CLAP-based cosine similarity reliably reflects perceptible differences in memorization severity when the gap between methods is sufficiently large. Agreement diminishes to 50\% and 33\% at medium and small margins, respectively, consistent with the expected noise floor of perceptual discrimination near the just-noticeable difference. For $\Delta FD_{vgg}$, a similar trend is observed, with the large-margin bucket reaching 75\% agreement. $\Delta FD_{pann}$ yields moderate agreement across margin levels, suggesting that PANNs-based embeddings are less tightly coupled to perceptual quality judgments in this setting. The weaker alignment observed at smaller margins likely reflects the inherent limits of human perceptual discrimination near the just-noticeable difference. However, the limited number of pairs in each margin bucket precludes strong conclusions in this regime.

\begin{table}[H]
\centering
\caption{Agreement between metric-based rankings and human perceptual judgments in a pairwise A/B listening study (12 samples, 11 participants). Pairs are stratified by the absolute metric margin into large, medium, and small buckets. Human consensus is labeled as strong ($>$70\%), moderate ($\geq$50\%), or weak ($<$50\%).}
\label{table:2}
\begin{tabularx}{\textwidth}{lCC}
\toprule
\textbf{Margin} ($\Delta \boldsymbol{SIM}\in [0.0014,0.1977]$) & \textbf{Agreement} & \textbf{Human consensus} \\
\midrule
Large ($>$0.09) & 100\% (3/3) & Strong \\
Medium (0.03--0.09) & 50\% (3/6) & Moderate \\
Small ($<$0.03) & 33\% (1/3) & Weak \\
\bottomrule
\end{tabularx}
\end{table}

\begin{table}[H]
\centering
\ContinuedFloat
\caption[]{Cont.}
\begin{tabularx}{\textwidth}{lCC}
\toprule
\textbf{Margin} (\textbf{$\Delta \boldsymbol{FD}_{\boldsymbol{pann}}\in [\mathbf{0.17},\mathbf{3.83}]$}) & \textbf{Agreement} & \textbf{Human consensus} \\
\midrule
Large ($>$2.0) & 67\% (2/3) & Moderate \\
Medium (0.7--2.0) & 67\% (4/6) & Moderate \\
Small ($<$0.7) & 33\% (1/3) & Weak \\
\midrule
\textbf{Margin} (\textbf{$\Delta \mathbf{FD}_{\boldsymbol{vgg}}\in [\mathbf{0.03},\mathbf{1.58}]$}) & \textbf{Agreement} & \textbf{Human consensus} \\
\midrule
Large ($>$0.7) & 75\% (3/4) & Strong \\
Medium (0.2--0.7) & 40\% (2/5) & Weak \\
Small ($<$0.2) & 0\% (0/3) & Weak \\
\bottomrule
\end{tabularx}
\end{table}

\subsection{Ablation Studies}

\begin{figure}[H]
  \includegraphics[width=0.99\linewidth]{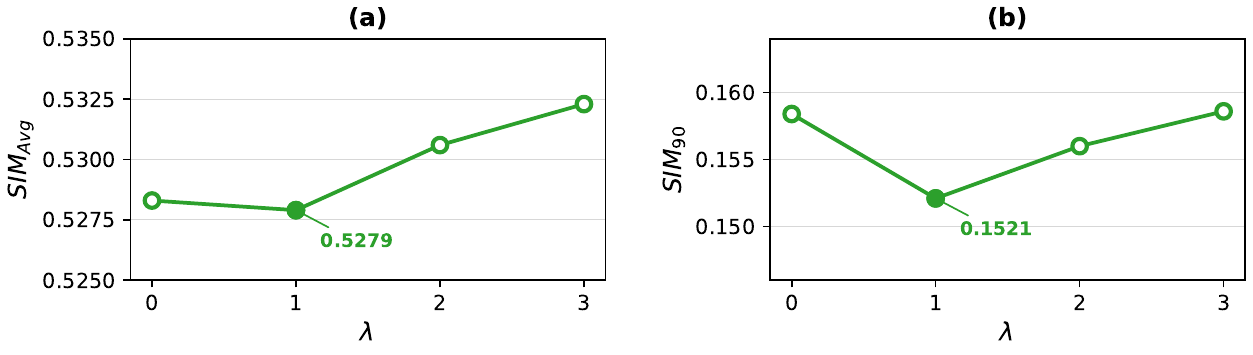}
  \caption{Effect of repulsion strength $\lambda$ on similarity metrics on MusicBench (1K). (\textbf{a}) $SIM_{Avg}$ and (\textbf{b}) $SIM_{90}$ both reach their minimum at $\lambda =1.0$, indicating that moderate repulsion most effectively reduces memorization risk.}
  \label{fig:4}
\end{figure}

In Table~\ref{table:1}, we compare two variants of RG, namely $\lambda =0.0$, which applies only risk-based trajectory selection without repulsion, and $\lambda =1.0$, which incorporates the repulsive term during sampling. Both variants maintain fidelity metrics close to the baseline across dataset scales. However, incorporating the repulsive term consistently results in lower $\mathit{SIM}_{Avg}$ values, indicating that explicit trajectory separation provides additional mitigation effects beyond trajectory selection alone. These patterns persist in both the 1K and full-data regimes, highlighting the stability and scalability of RG with respect to dataset size. To further examine the sensitivity of RG to the repulsion strength, we evaluate $SIM$ metrics for~$\lambda \in \{0.0,1.0,2.0,3.0\}$. As shown in Figure~\ref{fig:4}, both $SIM_{Avg}$ and $SIM_{90}$ reach their minimum at $\lambda =1.0$. Increasing $\lambda$ beyond this point yields higher similarity values, suggesting that excessive repulsion destabilizes the denoising trajectory rather than further reducing memorization.

\begin{figure}[H]
  \includegraphics[width=\linewidth]{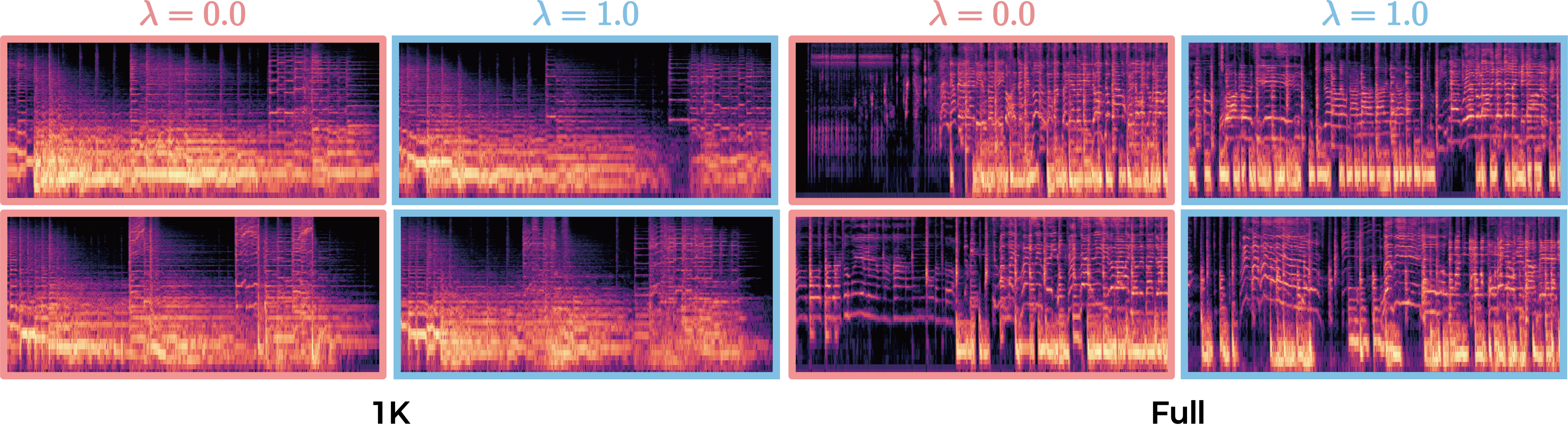}
  \caption{Examples of generated spectrogram pairs under different repulsive scales $\lambda$. From the same prompt, $\lambda =0.0$ (pink) yields similar outputs, whereas $\lambda =1.0$ (blue) produces more divergent results, showing that repulsive guidance enhances diversity by avoiding the shared attraction basin.}
  \label{fig:5}
\end{figure}

To provide qualitative evidence of the repulsive term's effect, Figure~\ref{fig:5} illustrates spectrogram pairs generated from an identical text prompt under different repulsive scales. When $\lambda =0.0$, the two trajectories tend to converge toward highly similar outputs. In contrast, with $\lambda =1.0$, the trajectories evolve toward perceptually distinct realizations, indicating that the repulsive mechanism actively counteracts trajectory collapse. These qualitative observations align with the quantitative results, demonstrating that RG promotes controlled divergence between sampling paths, thereby reducing replication risk while preserving meaningful diversity.

\subsection{Trade-Off Analysis with Static Transition Point}

\begin{figure}[H]
  \includegraphics[width=0.80\linewidth]{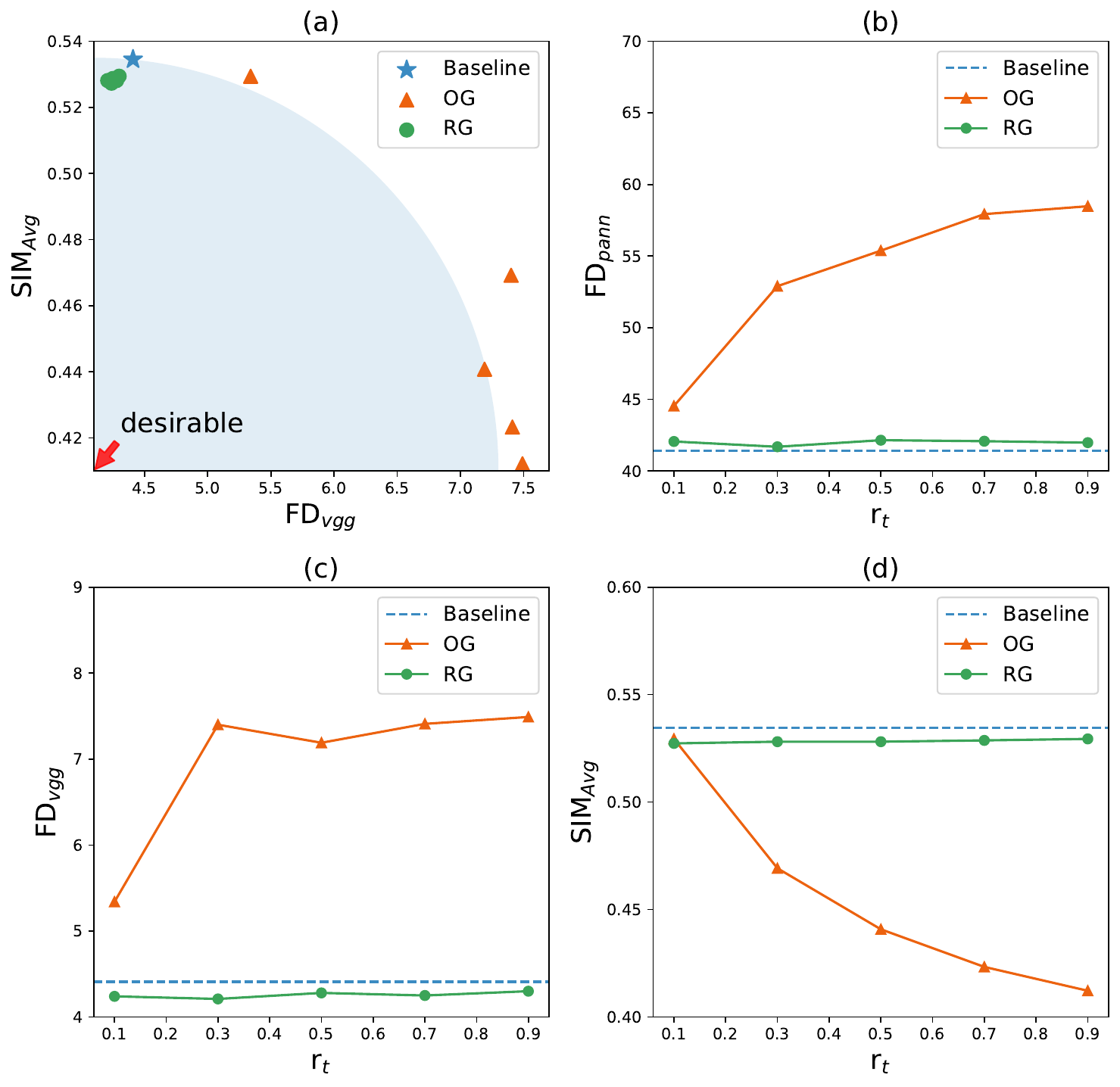}
  \caption{Comparison of RG and OG on MusicBench (1K) across application time rates $r_{t}$. (\textbf{a}) Pareto trade-off between $\mathit{FD}_{\mathrm{vgg}}$ and $\mathit{SIM}_{\mathrm{Avg}}$. Lower-left indicates better fidelity--safety. (\textbf{b}) $\mathit{FD}_{\mathrm{pann}}$ values across $r_{t}$. (\textbf{c}) $\mathit{FD}_{\mathrm{vgg}}$ values across $r_{t}$. (\textbf{d}) $\mathit{SIM}_{\mathrm{Avg}}$ values across $r_{t}$.}
  \label{fig:6}
\end{figure}

Following~\cite{OG}, we further evaluate RG under a static transition schedule defined as $\tau _{\mathrm{static}}=T\times (1-r_{t})$, where the application rate $r_{t}\in \{0.1,0.3,0.5,0.7,0.9\}$. Figure~\ref{fig:6} presents the results on the 1K dataset. Figure~\ref{fig:6}a illustrates the Pareto relationship between $\mathit{FD}_{vgg}$ and $\mathit{SIM}_{\mathrm{Avg}}$. As $r_{t}$ increases, OG progressively reduces similarity. However, this reduction is accompanied by a marked increase in $\mathit{FD}_{vgg}$, indicating substantial fidelity degradation. In contrast, RG remains close to the baseline across both metrics, occupying a stable region near the lower-left area of the trade-off space. Figure~\ref{fig:6}b--d provide a more detailed view across individual metrics. For OG, both $\mathit{FD}_{pann}$ and $\mathit{FD}_{vgg}$ increase sharply as $r_{t}$ grows, while $\mathit{SIM}_{\mathrm{Avg}}$ decreases. This pattern reflects an explicit fidelity--safety trade-off driven by stronger intervention. However, RG exhibits minimal variation in fidelity metrics across all $r_{t}$ values, while maintaining a moderate reduction in similarity relative to the baseline.

\begin{figure}[H]
  \includegraphics[width=0.80\linewidth]{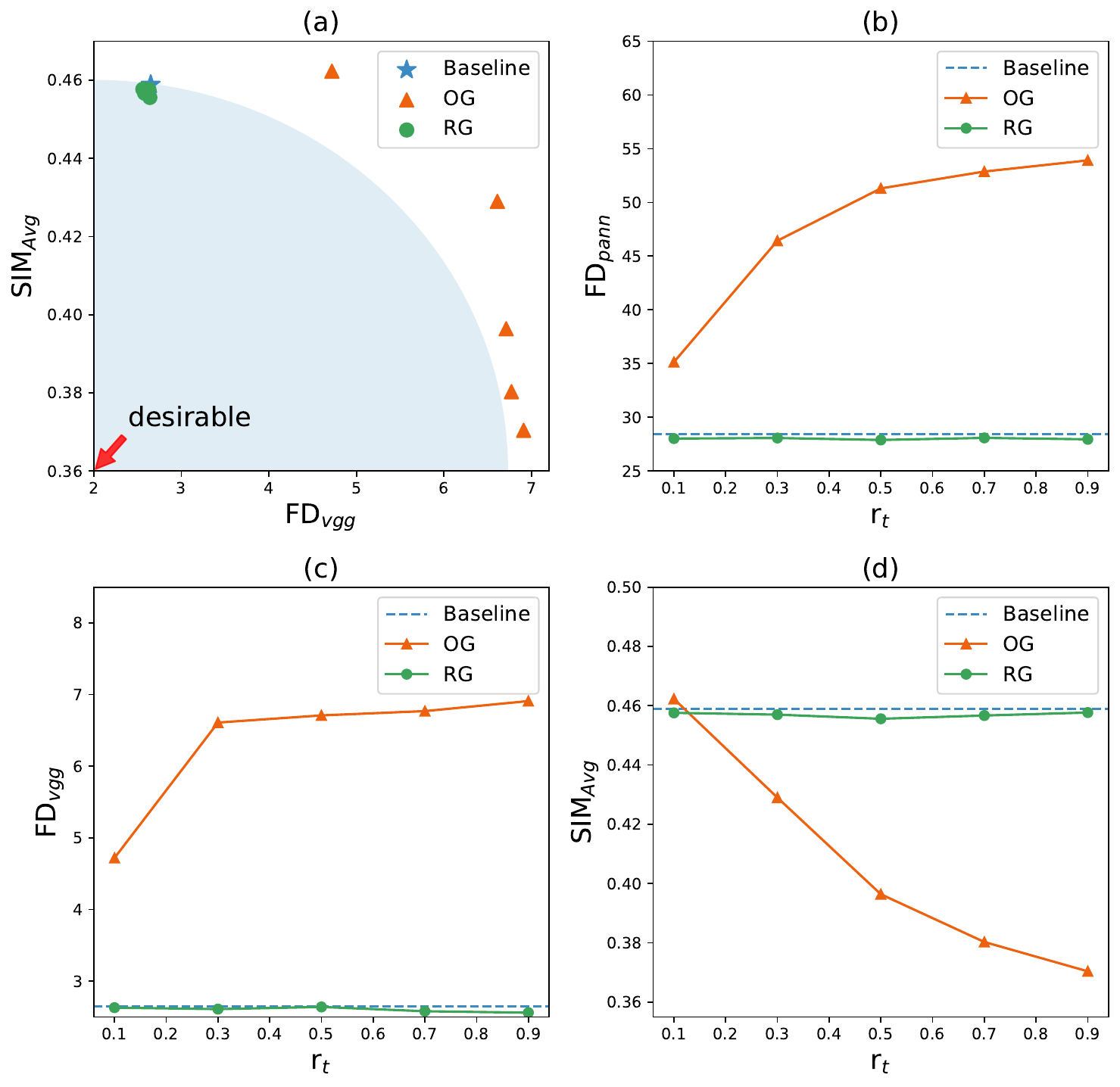}
  \caption{Comparison of RG and OG on MusicBench (Full) across application time rates $r_{t}$. (\textbf{a}) Pareto trade-off between $\mathit{FD}_{\mathrm{vgg}}$ and $\mathit{SIM}_{\mathrm{Avg}}$. Lower-left indicates better fidelity--safety. (\textbf{b}) $\mathit{FD}_{\mathrm{pann}}$ values across $r_{t}$. (\textbf{c}) $\mathit{FD}_{\mathrm{vgg}}$ values across $r_{t}$. (\textbf{d}) $\mathit{SIM}_{\mathrm{Avg}}$ values across $r_{t}$.}
  \label{fig:7}
\end{figure}

Figure~\ref{fig:7} reports the same analysis on the full MusicBench dataset. The overall trends remain consistent. OG again demonstrates a monotonic reduction in similarity accompanied by substantial fidelity degradation as $r_{t}$ increases. By contrast, RG preserves fidelity metrics near baseline levels across all application rates and maintains stable similarity values, showing no evidence of escalating distortion under stronger scheduling.

Taken together, Figures~\ref{fig:6} and~\ref{fig:7} suggest that RG mitigates memorization by guiding sampling trajectories toward a stable region of the fidelity--safety landscape. Unlike approaches that invert or counteract conditional guidance, RG introduces controlled divergence between parallel trajectories while preserving the primary conditional direction. This mechanism reduces memorization without sacrificing prompt alignment or perceptual quality. Importantly, this behavior generalizes across dataset scales and a wide range of scheduling configurations, indicating that RG functions as a stable and practically deployable inference-time mitigation strategy.

\section{Discussion}
\label{sec:6}

\subsection{Computational Cost Analysis}

Table~\ref{table:3} shows the computational overhead introduced by RG. Compared to standard sampling, RG increases the inference time per batch by approximately $1.78\times$ (+77.99\%) and memory usage by $1.21\times$ (+21.35\%). This overhead primarily stems from the dual-trajectory sampling mechanism, which requires evaluating both repulsive guidance paths during denoising. While the reduction in similarity metrics is modest, RG consistently mitigates memorization tendencies without degrading fidelity, which is critical in practical settings. From an ethical and deployment perspective, this trade-off remains meaningful, as even partial reduction of unintended replication can help reduce risks associated with copyrighted data. Moreover, the additional cost remains moderate and can be further mitigated through simple optimizations, including shared computation across trajectories, early stopping when a clear risk gap emerges, and restricting RG to early denoising steps. Future work may further improve efficiency via single-trajectory approximations while preserving the benefits of RG.

\begin{table}[H]
\centering
\caption{Computational cost comparison of RG and baseline sampling methods on MusicBench (1K). Results are reported as mean $\pm$ standard deviation over 10 runs. The last row shows the relative overhead of RG compared with the No Mitigation baseline.}
\label{table:3}
\begin{tabularx}{\textwidth}{lCC}
\toprule
\textbf{Model} & \textbf{Time per Batch (s)} & \textbf{Memory per Batch (MB)} \\
\midrule
No Mitigation & 18.2340 $\pm$ 0.0571 & 6521.4 $\pm$ 0.1 \\
RT & 18.5812 $\pm$ 0.1926 & 6522.1 $\pm$ 0.5 \\
WR & 18.2894 $\pm$ 0.0545 & 6521.4 $\pm$ 0.1 \\
RNA & 18.2908 $\pm$ 0.0546 & 6521.4 $\pm$ 0.1 \\
OG & 18.2564 $\pm$ 0.0571 & 6521.4 $\pm$ 0.1 \\
RG (Ours) & 32.4546 $\pm$ 0.0736 & 7913.7 $\pm$ 0.2 \\
\midrule
Overhead (RG/Baseline) & 1.78$\times$ & 1.21$\times$ \\
\bottomrule
\end{tabularx}
\end{table}

\subsection{Comparison with Detection-Based Approaches}

Detection-based methods such as AMG~\cite{AMG} require evaluating similarity to training data at each denoising step in order to determine whether guidance should be activated. Even if intermediate decoding and embedding extraction are precomputed and cached, the method still necessitates nearest-neighbor search over the training dataset, resulting in a computational cost that scales with $\mathcal{O}(T\cdot |\mathcal{X}|)$. Although AMG may activate guidance only adaptively, the per-step retrieval cost over the training set becomes nontrivial as dataset scale grows. Beyond the computational burden, AMG fundamentally requires access to the full training set at inference time, which is often infeasible for pretrained or proprietary models.

In contrast, RG operates without explicit comparison to training data. Instead, it relies on trajectory-level signals, leading to a dataset-independent complexity of $\mathcal{O}(T)$. Although RG introduces a constant-factor overhead due to dual trajectory sampling (approximately 1.78$\times$ in wall-clock time, as reported in Table~\ref{table:3}), it avoids embedding computation and per-step dataset search. This distinction makes RG particularly suitable for large-scale music datasets, where repeated nearest-neighbor search over tens of thousands of samples becomes a significant computational bottleneck. Moreover, the absence of training data access further improves its practicality in real-time and deployment settings.

\subsection{Generalizability to Other Text-to-Audio Tasks}

Although RG is evaluated on text-to-music generation, its formulation generalizes naturally to other text-to-audio tasks, including sound effect generation~\cite{SoundEffect1}, Foley synthesis~\cite{Foley1,Foley2}, and environmental audio generation~\cite{EnvAudio}. The underlying mechanisms, namely trajectory convergence and elevated CFG magnitudes, have been identified as general drivers of memorization across diffusion models, and are equally applicable in settings where models are trained on finite or repetitive datasets. Since RG does not rely on domain-specific features, training data access, or architectural modifications, it can be applied to other latent diffusion-based text-to-audio systems with minimal adaptation.

\section{Conclusions}
\label{sec:7}

This work proposed repulsive guidance (RG), an inference-time approach designed to mitigate memorization in text-to-music diffusion models. By encouraging controlled \mbox{divergence between} dual diffusion trajectories and selecting the path with lower accumulated risk, RG provides a practical mechanism for mitigating unintended replication. The method preserves prompt alignment and fidelity while offering a complementary perspective on the broader fidelity--safety trade-off observed in generative models. Experimental results on MusicBench demonstrate that RG reliably reduces similarity to training data with minimal impact on audio quality, and that its behavior remains stable across dataset scales and application schedules. Future work includes deepening the theoretical understanding of CFG-based risk indicators, extending RG toward adaptive or content-aware variants, and improving computational efficiency through strategies such as shared-trajectory sampling. We will also explore more perceptually aligned evaluation protocols for music generation~\cite{FADAdapt}, including improved $FD$ configurations and kernel-based alternatives such~as~KAD~\cite{KAD}.

\vspace{6pt}

\authorcontributions{Conceptualization, T.K.; methodology, T.K.; software, T.K. and H.L.; validation, M.-J.K. and C.W.A.; formal analysis, T.K. and H.L.; investigation, T.K. and H.L.; resources, C.W.A.; data curation, T.K.; writing---original draft preparation, T.K.; writing---review and editing, H.L., M.-J.K. and C.W.A.; visualization, T.K.; supervision, M.-J.K.; project administration, C.W.A.; funding acquisition, M.-J.K. and C.W.A. All authors have read and agreed to the published version of the manuscript.}

\funding{This work was supported by the Basic Science Research Program through the National Research Foundation of Korea (NRF) funded by the Ministry of Education (RS-2023-00247900) and the Institute of Information \& Communications Technology Planning \& Evaluation (IITP) grant funded by the Korea government (MSIT) (No. 2019-0-01842, Artificial Intelligence Graduate School Program (GIST) \& the Artificial Intelligence Convergence Innovation Human Resources Development (IITP-2023-RS-2023-00256629)); and the ITRC (Information Technology Research Center) Support Program (IITP-2026-RS-2024-00437718).}

\dataavailability{The data presented in this study are openly available in~\cite{Mustango}.}

\acknowledgments{We appreciate the high-performance GPU computing support of HPC-AI Open Infrastructure via GIST SCENT.}

\conflictsofinterest{The authors declare no conflicts of interest.}

\abbreviations{Abbreviations}{
The following abbreviations are used in this manuscript:\\[9.6pt]
\noindent
\begin{tabular}{@{}ll}
RG & Repulsive Guidance \\
OG & Opposite Guidance \\
CFG & Classifier-Free Guidance \\
FD & Fréchet Distance \\
$\mathrm{FD}_{\mathrm{pann}}$ & Fréchet Distance computed using PANNs embeddings \\
$\mathrm{FD}_{\mathrm{vgg}}$ & Fréchet Distance computed using VGGish embeddings \\
$\mathit{SIM}_{\mathrm{Avg}}$ & Average cosine similarity to training samples \\
$\mathit{SIM}_{90}$ & Proportion of samples with cosine similarity $>0.9$ \\
DDPM & Denoising Diffusion Probabilistic Model \\
CLAP & Contrastive Language--Audio Pretraining \\
PANNs & Pretrained Audio Neural Networks \\
LDM & Latent Diffusion Model \\
\end{tabular}
}

\begin{adjustwidth}{-\extralength}{0cm}
\reftitle{References}

\PublishersNote{}
\end{adjustwidth}

\end{document}